\documentclass[journal]{IEEEtran}

\usepackage{cite}
\usepackage{amsmath,amssymb,amsthm,amsfonts,stackengine}
\usepackage{bbm}
\usepackage{graphicx}
\usepackage[caption=false,font=footnotesize]{subfig}
\usepackage{textcomp}
\usepackage[utf8]{inputenc}
\usepackage{times}
\usepackage{mathrsfs}
\usepackage{enumerate}
\usepackage{float}
\usepackage{multirow}
\usepackage{etoolbox}
\usepackage{accents}
\usepackage{algorithmicx}
\usepackage{algorithm}
\usepackage{algpseudocode}
\usepackage{tabularx}
\usepackage{xcolor}
\usepackage{cuted}

\makeatletter
\patchcmd{\float@caption}{\normalsize}{\footnotesize}{}{}
\makeatother

\allowdisplaybreaks

\def\BibTeX{{\rm B\kern-.05em{\sc i\kern-.025em b}\kern-.08em
    T\kern-.1667em\lower.7ex\hbox{E}\kern-.125emX}}

\IEEEoverridecommandlockouts

\begin{document}
\bstctlcite{IEEEexample:BSTcontrol}
\title{A Robust SI-Aware Hierarchical Phase-Only Codebook for mmWave ISAC Systems}
\author{
\IEEEauthorblockN{Ali Rezapour,  S. Mohammad Razavizadeh,~\IEEEmembership{Senior Member,~IEEE}, and Henk Wymeersch,~\IEEEmembership{Fellow,~IEEE}\\ }
\thanks{A. Rezapour and S. M. Razavizadeh are with the School of Electrical Engineering, Iran University of Science \& Technology (IUST), Tehran, Iran
(e-mail: ali\_rezapour@elec.iust.ac.ir; smrazavi@iust.ac.ir), Henk Wymeersch is with the Department of Electrical Engineering, Chalmers University
of Technology, 41296 Gothenburg, Sweden (e-mail: henkw@chalmers.se).}
}
\maketitle
\begin{abstract}
We propose HCBSIR, a self-interference (SI)-aware hierarchical
phase-only codebook for coarse-to-fine beam alignment in narrowband
monostatic millimeter-wave integrated sensing and communications. A
robust alternating-optimization and semidefinite-relaxation method
designs one primary transmit/receive codeword pair with prescribed
flat-top coverage under constant-modulus and uncertain-SI constraints.
Rotation and broadening then generate the hierarchy without repeating
the main optimization; a rotation-aware variant can enforce SI limits
for every rotated beam pair. In a single-user, single-LoS-target setting,
HCBSIR provides effective SI mitigation and favorable communication and
sensing performance relative to conventional and SI-aware benchmarks.
Its hierarchical search also uses substantially fewer beam-pair
measurements than exhaustive sweeping.
\end{abstract}


\section{Introduction}
Future sixth-generation wireless networks are expected to jointly support
high-rate communication and accurate sensing. This has made integrated
sensing and communication (ISAC) a central research direction
\cite{hao2024joint,xue2024survey}. Millimeter-wave (mmWave) operation is
particularly attractive because its large bandwidth supports both high data
rates and fine sensing resolution. Its severe propagation loss, however,
requires large arrays and narrow-beam alignment \cite{song2019efficient,
hur2013millimeter}. In a monostatic ISAC base station, simultaneous
transmission and sensing reception additionally expose the receiver to
self-interference (SI) through Tx--Rx coupling. Conventional DFT codebooks
provide directional coverage but do not control this coupling.

Phase-only analog beamforming is attractive at mmWave because it avoids an
RF chain and data converters at every antenna, but it restricts each array
to constant-modulus weights \cite{zhuo2024multi,najafabadi2022low}. The
resulting array-weight vectors can be designed offline and stored in a
codebook, with only the selected codeword depending on the channel
\cite{zhang2017codebook}. Exhaustive Tx/Rx beam-pair search is costly.
Hierarchical codebooks (HCBs) instead use wide-to-narrow layers to enable
coarse-to-fine alignment \cite{alkhateeb2014channel,yu2020improved}.

This paper investigates a hierarchical phase-only analog codebook for a
narrowband monostatic mmWave ISAC base station with co-located but separate
Tx/Rx arrays. The codebook must provide prescribed sector coverage, support
rotation and broadening, obey constant-modulus hardware, and limit residual
SI under channel uncertainty. SI-aware codebook design has been considered
for full-duplex mmWave communication \cite{wang2020self,roberts2023lonestar},
but its extension to a hierarchical ISAC codebook raises additional
coverage, recovery, and all-pair-feasibility questions.

Existing ISAC codebooks address inter-codeword separation without SI
\cite{chen2022pre}, beampattern fitting in bi- or multistatic settings
\cite{pucci2024performance}, or phase-quantized near-field codeword design
\cite{chai2026discrete}. Spillover-aware designs commonly assume a known
spillover channel and do not construct a multi-resolution hierarchy
\cite{sakhnini2023codebook}. These approaches do not jointly address
uncertain SI, phase-only recovery, and hierarchical construction for the
monostatic setting considered here.

The closest SI-aware baseline, CISSIR \cite{hernangomez2025cissir},
modifies flat Tx/Rx reference codebooks through separate SDP-based designs.
For phased arrays, its relaxed solution is not generally rank one, so the
quality of recovered phase-only codewords depends on the relaxation. In
contrast, our procedure applies Gaussian randomization, dehomogenization,
and constant-modulus projection, followed by an explicit SI-feasibility
check. It then constructs a multi-resolution hierarchy from one optimized
primary codeword pair, avoiding additional primary-codeword SDPs.

The contributions are as follows:
\begin{itemize}
   \item We formulate a robust, SI-aware phase-only design for the primary
   Tx/Rx codeword pair. The design approximates prescribed flat-top
   beampatterns under constant-modulus hardware and uncertain-SI
   constraints, and an AO--SDR procedure with randomized recovery produces
   implementable codewords.
   \item We construct the remaining hierarchy through beam rotation and
   broadening without re-solving the main SI-constrained problem for every
   codeword. A rotation-aware variant explicitly enforces the SI limit over
   all rotated Tx/Rx beam pairs when all-pair compliance is required.
   \item We compare the resulting codebook with multilevel DFT and
   phased-array CISSIR. The evaluation quantifies beampattern quality,
   training overhead, residual SI, communication rate, and sensing
   performance under the considered single-user, single-LoS-target model.
\end{itemize}

The remainder of the paper presents the system model and formulation,
the proposed codebook construction, and the numerical evaluation.

\textbf{Notations:} Scalars, vectors, and matrices are denoted by
lower-case, bold lower-case, and bold upper-case letters, respectively.
Standard notation is used for expectation, vector/Frobenius norms,
diagonal, trace, rank, transpose, Hermitian transpose, and the Hadamard
product. A \emph{codeword} is an array-weight vector; its spatial radiation
pattern is a \emph{beam}.

\section{System Model}
\begin{figure}[t]
    \centering
\includegraphics[width=.9\columnwidth]{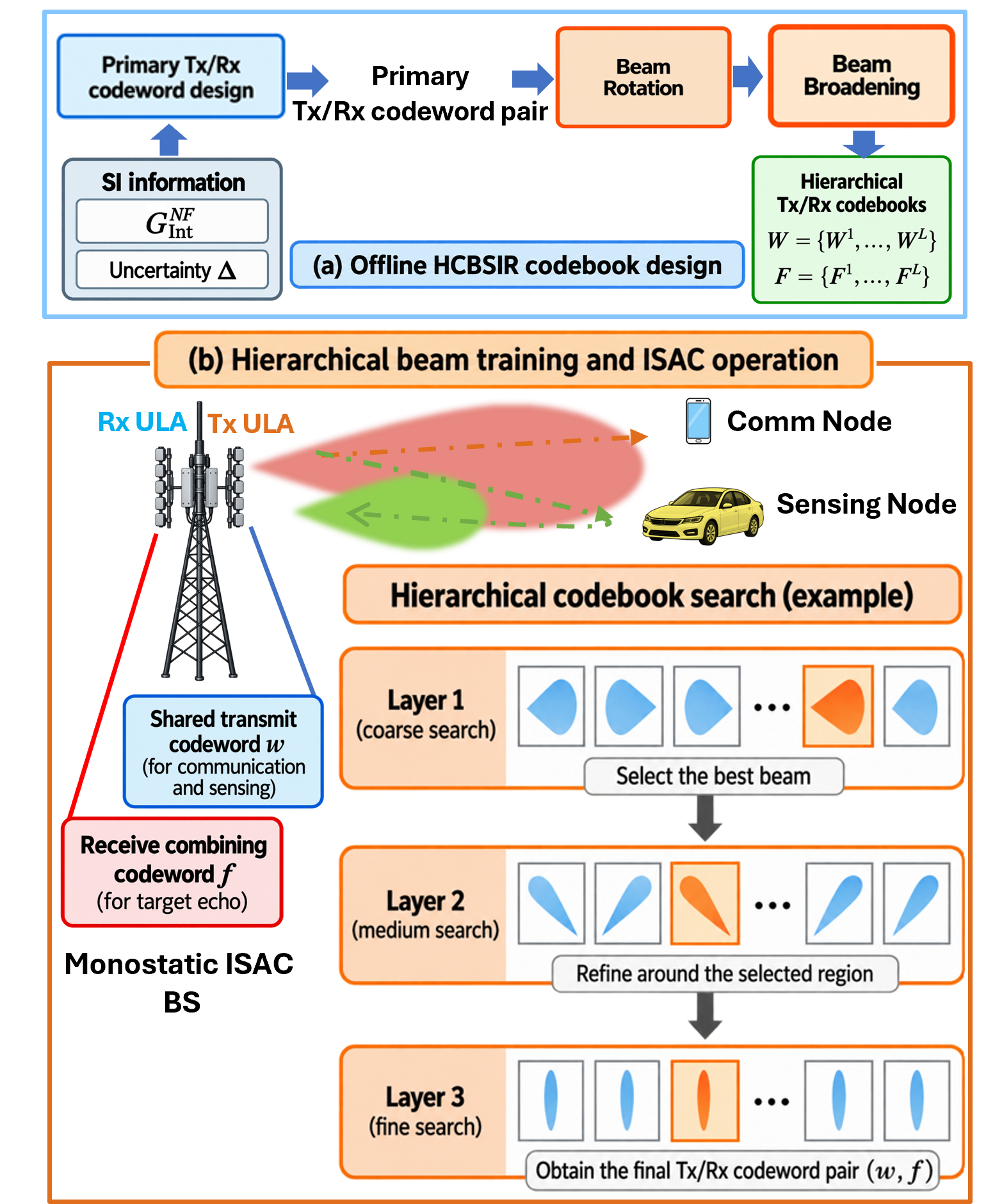}
    \caption{HCB design flow and online beam training for a binary
    hierarchy (\(m=2\)). Offline SI-aware Tx/Rx codebook design is followed
    by layer-by-layer beam-pair refinement for joint communication and
    sensing operation.}
    \label{fig1}
\end{figure}

We consider an mmWave ISAC base station (BS) equipped with a uniform linear array (ULA) for both transmission and reception, consisting of \(N_t\) and \(N_r\) antennas, respectively. The BS employs transmit and receive phase-only analog beamforming codebooks implemented by phase-shifter networks. Accordingly, each transmit and receive codeword satisfies the constant-modulus constraints and only the phases of the antenna weights are optimized.
All antennas are spaced at half-wavelength intervals in each array. The transmit and receive array response vectors, denoted by $\mathbf{a}(N_t, \theta_t)$ and $\mathbf{a}(N_r, \theta_r)$, respectively, correspond to the angles of departure ($\mathrm{AoD} = \theta_t$) and arrival ($\mathrm{AoA} = \theta_r$). These array response vectors can be computed based on the geometry of the BS arrays as follows
\begin{equation}
\mathbf{a}(N,\theta) =\begin{bmatrix} 1, e^{j\pi\theta}, \dots, e^{j\pi\theta(N-1)} \end{bmatrix}^T
\label{eq1}
\end{equation}
and $\theta = \frac{2d}{\lambda}\sin(\Theta)$, where $\Theta$ denotes the physical AoA or AoD of channel.
The hierarchical beam sweeping is implemented in both the transmitter and receiver arrays to align codewords for two types of operations: (i) communication, which includes initial access and data transmission, and (ii) sensing, which involves target detection and parameter estimation.
In each beam-training interval, one BS transmit codeword and one BS receive codeword are
sequentially probed to select a pair from the multilevel codebook.\footnote{
With one Tx RF chain, communication and sensing share a transmit codeword.
Independent beams require additional RF chains \cite{qi2022hybrid},
multi-lobe codewords, or time-domain switching and are outside our scope.}
As illustrated in Fig.~\ref{fig1}, the proposed codebook
consists of an offline SI-aware hierarchical codebook design followed by
hierarchical beam training and ISAC operation. In the design phase,
phase-only Tx/Rx codebooks are optimized under SI-channel uncertainty.
During beam training, the BS progressively refines the angular search.
The selected transmit codeword is shared by communication and target
illumination, while the receive codeword combines the target echo.

\subsection{Codebook Structure}

Let $\mathcal{W}$ and $\mathcal{F}$ denote the transmit and receive
codebooks at the ISAC BS, respectively. The $l$th layer,
$l=1,\ldots,L$, contains $I_l$ codewords and is represented as
\begin{equation}
\mathcal{W}^{l}
=
\{\mathbf{w}^{l}_{1},\mathbf{w}^{l}_{2},\ldots,
\mathbf{w}^{l}_{I_l}\},
\qquad
\mathcal{F}^{l}
=
\{\mathbf{f}^{l}_{1},\mathbf{f}^{l}_{2},\ldots,
\mathbf{f}^{l}_{I_l}\}.
\label{eq2}
\end{equation}

Accordingly, the transmit and receive codebook matrices have dimensions
$N_t\times I_l$ and $N_r\times I_l$, respectively, with each column
representing one codeword.
At each layer, the codewords cover the normalized spatial domain
$[-1,1]$, which aligns with the physical angle interval \([-\pi/2,\pi/2]\).  We consider uniform sampling
\(\theta_i = -1 + \frac{2i - 1}{I_{l}}, i = 1, \dots, I_{l}\), $i=1,\ldots,I_l$, although nonuniform
sampling can also be employed \cite{maschietti2017robust}. Under uniform sampling, the spatial resolution is determined by the
finest-layer sector width, i.e., \(\Delta\theta=\frac{2}{I_L}\).
As an instance, the $i$th transmit codeword at layer $l$ can take the form
\(
\mathbf{w}^l_i =\mathbf{a}(N,\theta_i)
\)
with coverage
\(\mathcal{C}(\mathbf{w}^l_i)=[-1+2(i-1)/I_l,\,-1+2i/I_l]\).
The receive codeword is defined analogously.
It is essential to acknowledge that all beams in a layer have the same width, and each beam in the upper layer is composed of \(m\) beams from the lower layer. {This means that \(I_{l+1} = m \, I_{l}\), where} the sum of the coverage of these beams being equal to the coverage of the upper beam. The value of \(m\) is called the hierarchy factor. Subsequently, we identify the operating ranges of \(I_{l}\), \(l\), and \(m\) as defined by the proposed hierarchical scheme in section IV.

% \begin{figure*}[t]
% \centering
% \includegraphics[width=0.9\textwidth]{system model.png}
% \caption{Codebook structure and operating model for the proposed beam-training procedure {\(m = 2\)}.}
% \label{fig1}
% \end{figure*}
\subsection{ISAC Model}
During the beam training stage, the BS transmits a signal 
{$\mathrm{x} \in \mathbb{C}$,} {and the received signal at the downlink user through the single-carrier downlink communication
channel \(\mathbf{h} \in \mathbb{C}^{N_t \times 1}\)} is 
\begin{equation}
{y_c} = \mathbf{h}^\text{H}\,\mathbf{w}\,\mathbf{x}  + z_c,
\label{eq4}
\end{equation}
while the signal received by the monostatic receiver is 
\begin{equation}
{y_s} = \mathbf{f}^\text{H} \mathbf{G} \mathbf{w} \mathbf{x}  + \mathbf{f}^H \, \mathbf{z}_s,
\label{eq5}
\end{equation}
where the BS employs a transmit beamforming vector
$\mathbf{w} \in \mathbb{C}^{N_t \times 1}$ 
and a receive beamforming vector 
$\mathbf{f} \in \mathbb{C}^{N_r \times 1}$ 
to steer the desired signal. Under phase-only analog beamforming,
their entries satisfy the constant-modulus constraints
$|[\mathbf{w}]_p|=1/\sqrt{N_t}$, $p=1,\ldots,N_t$, and
$|[\mathbf{f}]_q|=1/\sqrt{N_r}$, $q=1,\ldots,N_r$.
In the BS receiver, $\mathbf{z}_s \in \mathbb{C}^{N_r \times 1}$ denotes additive white Gaussian noise (AWGN) 
with covariance $\sigma_{\mathbf{z}_s}^2 \mathbf{I}_{N_r}$, 
and $z_c$ represents AWGN at the communication user with variance $\sigma_{z_c}^2$.

According to \cite{11316595}, the sensing response matrix
$\mathbf{G}\in\mathbb{C}^{N_r\times N_t}$ comprises the target and
interference components, i.e.,
$\mathbf{G}=\mathbf{G}_{\mathrm{Tar}}+\mathbf{G}_{\mathrm{Int}}$.

The interference component may generally include direct near-field
SI coupling between the Tx and Rx arrays, together
with environment-dependent far-field interference arising from reflected
or scattered propagation \cite{roberts2021millimeter}. The
far-field interference can include UE- and clutter-related responses,
i.e.,
$\mathbf{G}_{\mathrm{Int}}^{\mathrm{FF}}
=
\mathbf{G}_{\mathrm{UE}}+\mathbf{G}_{\mathrm{Cl}}$.

For the considered far-field components, we adopt a dominant-path
response model \cite{liu2023joint},
{\begin{equation}
\mathbf{G}_x = \eta_{x} \, \mathbf{a}(N_r, \theta_x) \, \mathbf{a}^H(N_t, \theta_x), \quad x \in \{\text{UE}, \text{Tar}, \text{Cl}\}.
\label{eq8}
\end{equation}}
where $\eta_x = \sqrt{ \frac{\lambda^2 A \sigma_x}{(4\pi)^3 {R_x}^4}}$ is the corresponding propagation amplitude coefficient, incorporating
the round-trip path loss, antenna gain factor $A$, and radar
cross-section (RCS) $\sigma_{\xi}$ according to the radar range equation
\cite{skolnik1980introduction}.
The near-field SI component follows the spherical-wave model
\cite{jiang2005spherical,hojjati2026optimal},
$[\mathbf{G}_{\mathrm{Int}}^{\mathrm{NF}}]_{q,p}=
\sqrt{\eta_{q,p}}e^{-2\pi j d_{q,p}/\lambda}$, where $d_{q,p}$ and
$\eta_{q,p}$ are the distance and residual distance-dependent attenuation
between the $p$th Tx and $q$th Rx antennas, respectively.

In practice, the interference response is imperfectly known due to
unmodeled far-field contributions and near-field calibration/modeling
errors. For robust codebook design, these effects are represented by an
aggregate uncertainty matrix with i.i.d. zero-mean complex Gaussian
entries \cite{roberts2023lonestar}, yielding the imperfect SI-channel
estimate
\begin{equation}
\hat{\mathbf{G}}_{\mathrm{Int}}
=
\mathrm{g}_{\mathrm{Int}}
\left(
\mathbf{G}_{\mathrm{Int}}^{\mathrm{NF}}
+
\boldsymbol{\Delta}
\right),
\;
[\boldsymbol{\Delta}]_{q,p}
\sim\mathcal{CN}(0,\epsilon^2),
\quad \forall p,q.
\label{eq10}
\end{equation}
where \(\mathbf{\Delta}\) captures the uncertainty components, $\mathrm{g}_{\mathrm{Int}}$ is the large-scale SI amplitude coefficient, and \(\epsilon^2\) represents the per-entry uncertainty variance.

\subsection{Problem Formulation}

We first design a primary Tx/Rx ISAC codeword pair that provides the
prescribed angular-sector coverage under phase-only hardware and SI
constraints. The remaining hierarchical codewords are then generated
from the optimized primary pair through beam rotation and broadening. Furthermore, we evaluate the SI awareness associated with the codewords
derived from the primary codeword.
To enable a tractable formulation, the angular domain is uniformly discretized into a set of $Q$ sampled directions $\{\theta_q\}_{q=1}^{Q}$ using regular sampling.
The beam response of the $i$th transmit
codeword in the $l$th layer,
$\mathbf{w}_i^l\in\mathcal{W}^l$, over this grid is given by
\begin{equation}
g_t(\mathbf{w}^l_{i},\theta)=\mathbf{a}(N_t,\theta)^{H}\mathbf{w}^l_{i}=\sum_{k=1}^{N_t} [\mathbf{w}^l_{i}]_k\, e^{-j\pi (k-1)\theta}.
\label{eq11}
\end{equation}
Similarly, the receive beam response is denoted by
$g_r(\mathbf{f}^l_i,\theta)$.

Next, we define the $i$th ideal sampled response
$\mathbf{v}_x^i\in\mathbb{C}^{Q\times1}$ for $x\in\{t,r\}$,
corresponding to the Tx and Rx sides, respectively. At the finest layer,
the normalized spatial domain is partitioned into $I_{L_x}$ equal
sectors, each with width
\(
|\mathcal{C}(\mathbf{v}_x^i)|=\frac{2}{I_{L_x}}.
\) 
To ensure a flat-top beam pattern with uniform gain over the target region and zero leakage elsewhere, the ideal beam is formulated as:
\begin{equation}
\mathbf{v}_x^i
=
\sqrt{I_{L_x}}\;
\mathbf{1}_{\{\theta_q \in \mathcal{C}(\mathbf{v}_x^i)\}}
\in \mathbb{C}^{Q},
\quad x\in\{t,r\},
\label{eq12}
\end{equation}
where $\mathbf{1}_{\{\theta_q \in \mathcal{C}(\mathbf{v}_x^i)\}}$ is the indicator vector whose $q$-th entry ($q=1,\ldots,Q$) is one if the angle $\theta_q$ lies within $\mathcal{C}(\mathbf{v}_x^i)$, and zero otherwise. The amplitude scaling \(\sqrt{I_{L_x}}\), obtained from
\(\sqrt{2/|\mathcal{C}(\mathbf{v}_x^i)|}\), normalizes the average beam power over the angular domain. 
Note that \eqref{eq12} specifies only the desired magnitude response of the ideal beam.
 The phase alignment required for the complex mean-squared error (MSE) formulation is obtained through the iterative phase update in Algorithm~1, where the magnitude response in \eqref{eq12} is combined with the updated phase vector to construct the complex ideal beam.

Stacking the \(Q\) sampled transmit responses gives
\(\boldsymbol{g}_{t}(\mathbf{w}_i^l)=\mathbf{A}_t\mathbf{w}_i^l\),
where \(\mathbf{A}_t\in\mathbb{C}^{Q\times N_t}\) contains the sampled
Tx steering vectors. Similarly,
\(\boldsymbol{g}_{r}(\mathbf{f}_i^l)=\mathbf{A}_r\mathbf{f}_i^l\).
Finally, the primary codeword design is formulated by
minimizing the MSE between the beam of the designed codewords and that of the ideal beam $\mathbf{v}_x^i$ over the sampled angular directions.
For the sake of simplicity, we omit the notation of $l$ and $i$. Thus, we formulate the objective function and corresponding constraints to achieve the primary codeword design as follows
\begin{align}
\arg \min_{\mathbf{w},\, \mathbf{f}} \quad & 
{(1-\beta)} \| \boldsymbol{g}_{t} - \mathbf{v}_{t} \|_{2}^{2} + 
{\beta} \| \boldsymbol{g}_r - \mathbf{v}_{r} \|_{2}^{2} \tag{9} \label{problem:optimization} \\[2pt]
\text{s.t} \quad
&
|[\mathbf{w}]_p| = \frac{1}{\sqrt{N_t}},
\qquad p=1,\ldots,N_t,
\tag{9a} \label{eq:constraint1} \\[1pt]
&
|[\mathbf{f}]_q| = \frac{1}{\sqrt{N_r}},
\qquad q=1,\ldots,N_r,
\tag{9b} \label{eq:constraint2} \\[1pt]
&  \mathbb{E}_{\mathbf{\Delta} }\left[\big\|\mathbf{f}^H \hat{\mathbf{G}}_{\mathbf{Int}}  \mathbf{w} \big\|^2\right] 
 \leq \Gamma_{th}\tag{9c} \label{eq:constraint3}
\end{align}
\setcounter{equation}{9}
where $\beta \in [0,1]$ balances the Tx and Rx beampattern errors.
Specifically, $\beta=0$ and $\beta=1$ correspond to Tx-only and
Rx-only optimization, respectively, while $0<\beta<1$ enables joint
Tx/Rx design. Constraints \eqref{eq:constraint1} and
\eqref{eq:constraint2} enforce phase-only constant-modulus beamforming,
whereas \eqref{eq:constraint3} limits the expected Tx--Rx SI coupling
to $\Gamma_{th}$ using the estimated SI channel
$\hat{\mathbf{G}}_{\mathrm{Int}}$ and its uncertainty model.
Problem~\eqref{problem:optimization} does not directly include a
target-dependent sensing metric, since the codebook is designed offline
prior to target acquisition, when target direction or response
information is unavailable. Instead, the design ensures the required
angular-sector coverage and phase-only feasibility while exploiting
target-independent SI information. Target-dependent sensing metrics,
such as target gain and detection probability, are subsequently used
for beam selection and performance evaluation.
Problem~\eqref{problem:optimization} is non-convex due to the
constant-modulus constraints and the coupling between $\mathbf{w}$ and
$\mathbf{f}$ in the SI constraint, further complicated by the SI-channel
uncertainty.
\section{Proposed Solution}
We optimize one finest-layer primary Tx/Rx pair and obtain the remaining
codewords by ULA beam rotation and broadening, avoiding a separate
solution of Problem~\eqref{problem:optimization} for every beam. The
resulting hierarchical patterns are evaluated in
Fig.~\ref{fig5}.

\subsection{Primary Codeword Design}

Theorem~\ref{thm:si-equivalence} converts the uncertain SI constraint into deterministic form;
homogenization and lifting then yield alternating SDP subproblems.
\newtheorem{theorem}{Theorem}
\begin{theorem}\label{thm:si-equivalence}
Under the uncertainty model in \eqref{eq10}, the expected-SI constraint
(15c) is equivalent to
\(\left|\mathbf f^{H}\mathbf G_{\mathrm{Int}}^{\mathrm{NF}}\mathbf w\right|^2
\leq\Gamma'_{\mathrm{th}}\), where
\(\Gamma'_{\mathrm{th}}=\Gamma_{\mathrm{th}}/|g_{\mathrm{Int}}|^2-
\epsilon^2\) for the unit-norm phase-only codewords.
\end{theorem}
\begin{proof} See Appendix~\ref{app:si-proof}.
\end{proof}

Thus, nontrivial feasibility requires
\(\epsilon^2<\Gamma_{\mathrm{th}}/|\mathrm{g}_{\mathrm{Int}}|^2\);
the simulation parameters satisfy this condition.

Now, we define $\mathbf{R}_t\in\mathbb{C}^{(N_t+1)\times(N_t+1)}$ and
$\mathbf{R}_r\in\mathbb{C}^{(N_r+1)\times(N_r+1)}$ as follows:
\begin{equation}
\begin{aligned}
\mathbf{R}_t =
\begin{bmatrix}
\mathbf{A}_t^H\mathbf{A}_t & -\mathbf{A}_t^H\mathbf{v}_t \\
-\mathbf{v}_t^H\mathbf{A}_t & \mathbf{v}_t^H\mathbf{v}_t
\end{bmatrix},
\mathbf{R}_r =
\begin{bmatrix}
\mathbf{A}_{r}^H\mathbf{A}_{r}  & -\mathbf{A}_{r}^H \mathbf{v}_{r} \\[4pt]
-\mathbf{v}_r^H\mathbf{A}_r & \mathbf{v}_{r}^H\mathbf{v}_{r}
\end{bmatrix}.
\label{eq17}
\end{aligned}
\end{equation}
With homogenized vectors
\(\tilde{\mathbf w}=[\mathbf w^T,1]^T\) and
\(\tilde{\mathbf f}=[\mathbf f^T,1]^T\), the objective becomes
\((1-\beta)\tilde{\mathbf w}^H\mathbf R_t\tilde{\mathbf w}
+\beta\tilde{\mathbf f}^H\mathbf R_r\tilde{\mathbf f}\).
We augment the SI channel as
\(\tilde{\mathbf G}_{\mathrm{Int}}^{\mathrm{NF}}
=\mathrm{blkdiag}(\mathbf G_{\mathrm{Int}}^{\mathrm{NF}},0)\).
Introducing the lifted variables
\(\tilde{\mathbf{W}}=\tilde{\mathbf{w}}\tilde{\mathbf{w}}^{H}\) and
\(\tilde{\mathbf{F}}=\tilde{\mathbf{f}}\tilde{\mathbf{f}}^{H}\), where
\(\tilde{\mathbf{W}}\in\mathbb{C}^{(N_t+1)\times(N_t+1)}\) and
\(\tilde{\mathbf{F}}\in\mathbb{C}^{(N_r+1)\times(N_r+1)}\) are Hermitian positive semidefinite
rank-one matrices, Problem~\eqref{problem:optimization} becomes
\begin{align}
\underset{\tilde{\mathbf{W}},\,\tilde{\mathbf{F}}}{\operatorname{minimize}} \quad
& (1-\beta)\operatorname{Tr}\!\left(\mathbf{R}_t\tilde{\mathbf{W}}\right)
+ \beta \operatorname{Tr}\!\left(\mathbf{R}_r\tilde{\mathbf{F}}\right)
\tag{11}\label{problem:SDR} \\[3pt]
\text{s.t.}\quad
& \operatorname{diag}\!\left(\tilde{\mathbf{W}}\right)
=
\left[
\frac{1}{N_t}\mathbf{1}_{N_t}^{T},\;1
\right]^{T},
\tag{11a}\label{eq:constraint111} \\[3pt]
& \operatorname{diag}\!\left(\tilde{\mathbf{F}}\right)
=
\left[
\frac{1}{N_r}\mathbf{1}_{N_r}^{T},\;1
\right]^{T},
\tag{11b}\label{eq:constraint112} \\[3pt]
& \operatorname{Tr}\!\left(
\tilde{\mathbf{F}}
\tilde{\mathbf{G}}_{\mathrm{Int}}^{\mathrm{NF}}
\tilde{\mathbf{W}}
\left(\tilde{\mathbf{G}}_{\mathrm{Int}}^{\mathrm{NF}}\right)^{H}
\right)
\leq \Gamma_{\mathrm{th}}',
\tag{11c}\label{eq:constraint113} \\[3pt]
& \tilde{\mathbf{F}}\succeq 0,\quad \tilde{\mathbf{W}}\succeq 0,
\tag{11d}\label{eq:constraint114} \\[3pt]
& \operatorname{rank}\!\left(\tilde{\mathbf{F}}\right)=1,\quad
\operatorname{rank}\!\left(\tilde{\mathbf{W}}\right)=1.
\tag{11e}\label{eq:constraint115}
\end{align}
\setcounter{equation}{11}

The diagonal constraints in \eqref{eq:constraint111} and \eqref{eq:constraint112}
enforce
\(|[\tilde{\mathbf{w}}]_p|^2=1/N_t\), \(p=1,\ldots,N_t\),
\(|[\tilde{\mathbf{f}}]_q|^2=1/N_r\), \(q=1,\ldots,N_r\), and unit modulus for the appended
homogenizing entries.

Alternating optimization fixes one lifted variable and updates the other.
Dropping the rank-one constraint makes each update an SDP solved with CVX
\cite{grant2020cvx}; the corresponding SI matrices are
\(\mathbf Q_{\tilde{\mathbf F}}=\tilde{\mathbf G}^H
\tilde{\mathbf F}\tilde{\mathbf G}\) and
\(\mathbf Q_{\tilde{\mathbf W}}=\tilde{\mathbf G}
\tilde{\mathbf W}\tilde{\mathbf G}^H\), where
\(\tilde{\mathbf G}=\tilde{\mathbf G}_{\mathrm{Int}}^{\mathrm{NF}}\).
Gaussian randomization \cite{wu2019intelligent} then generates candidate
vectors. Candidates with a near-zero homogenizing entry are discarded;
the others are dehomogenized and projected by retaining their phases and
setting their magnitudes to \(1/\sqrt{N_t}\) and \(1/\sqrt{N_r}\).
Among the projected SI-feasible candidates, the minimum-objective pair is
selected and its objective and SI violation are recorded.
\begin{figure}[t]
    \centering
\includegraphics[width=\columnwidth]{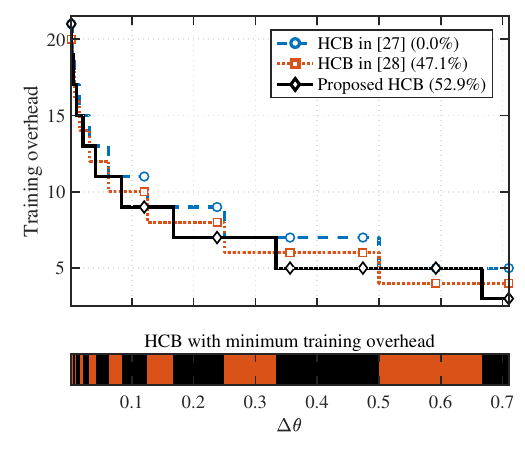}
    \caption{Beam-training overhead versus spatial resolution.}
    \label{fig2}
\end{figure}
Unlike the amplitude-relaxed LoneSTAR design
\cite{roberts2023lonestar} and the dominant-eigenvector recovery used by
phased-array CISSIR \cite{hernangomez2025cissir}, our randomization and
projection explicitly check constant-modulus and SI feasibility after
recovery. Table~\ref{tab:hierarchical_performance} reports the resulting
layer-wise objective, expected SI, and feasible beam pairs. The reported ripple corresponds to the reference transmit beam of each layer. The objective is reported
as the worst case over the generated codewords, whereas the
SI value denotes the maximum over all Tx/Rx beam pairs.
The SI feasible pairs indicate the number of beam pairs that
satisfy the prescribed SI constraint at each layer.

\begin{figure}[!t]
    \centering

    \subfloat[Post-projection objective across the outer iterations, with an inset showing
    the inner projected objective within a representative outer iteration.]
    {
        \includegraphics[width=0.9\columnwidth]
        {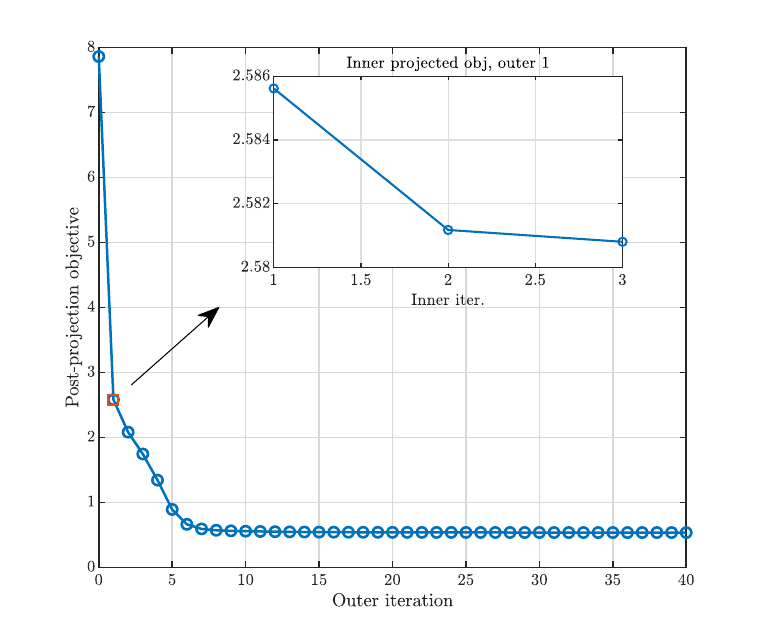}
        \label{fig3_a}
    }

    \vspace{0.4em}

    \subfloat[Post-projection SI level relative to the prescribed threshold.]
    {
        \includegraphics[width=0.9\columnwidth]
        {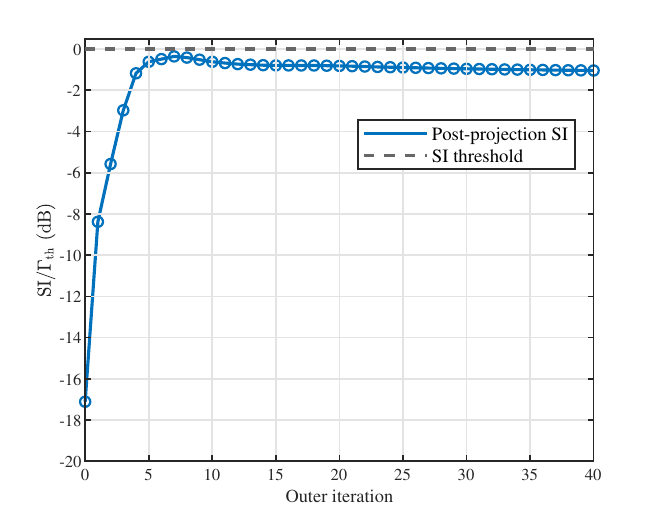}
        \label{fig3_b}
    }

    \caption{Post-projection behavior of the proposed phase-only
    beamforming algorithm.}
    \label{fig3}
\end{figure}

The iteration
traces of AO-SDR algorithm are provided in the Fig.~\ref{fig3}. The point indexed by $0$ corresponds to the initial projected codewords before applying the AO-SDR updates. As shown in Fig.~\ref{fig3}(a), the post-projection objective decreases rapidly during the initial outer iterations and then stabilizes. The inset provides a zoomed view of the projected objective within a representative inner AO loop, indicating that the inner updates mainly perform local refinements after the outer phase-alignment step has been fixed. Fig.~\ref{fig3}(b) depicts the post-projection SI level normalized by the prescribed threshold, where the $0$-dB line
corresponds to the SI threshold. The projected codewords remain below this threshold throughout the iterations. The reported SI values are evaluated using the recovered phase only codewords after Gaussian randomization and constant-modulus projection, including the uncertainty penalty term.
\begin{table*}[t]
\centering
\caption{Layer-wise post-projection performance and SI feasibility of the proposed hierarchical codebook.}
\label{tab:hierarchical_performance}
\renewcommand{\arraystretch}{1.15}
\setlength{\tabcolsep}{5pt}
\begin{tabular}{c c c c c c c}
\hline
\textbf{Layer} &
\textbf{Ref. beam} &
\textbf{Tx ripple (\%)} &
\textbf{Worst objective} &
\textbf{Max. expected SI (dB)} &
\textbf{SI-feasible pairs} &\\
\hline
1 & 2 & 8.78  & 0.33434 & $-34.35$ & 9/9 (100\%)     &\\
2 & 3 & 9.56  & 0.79931 & $-29.58$ & 36/36 (100\%)   & \\
3 & 5 & 21.96 & 0.56795 & $-24.92$ & 138/144 (95.8\%) &\\
\hline
\end{tabular}
\end{table*}
\subsection{Multilevel Codebook Construction}

Based on the primary codeword designed in Section~III-A, the complete
multilevel codebook is constructed through systematic beam rotation and
broadening. Codewords within the same hierarchical layer $l$ have the
same beamwidth but different steering directions. 
\subsubsection{Beam Rotation}
By designating $\mathbf{w}_{i}^{l}$ as the reference codeword for the
specified hierarchical layer $l$, any other codeword
$\mathbf{w}_{j}^{l}$ within the same layer is generated by adjusting its
beam coverage in the spatial domain as follows \cite{xiao2016hierarchical,qi2020hierarchical}:
\begin{equation}
\mathbf{w}_{j}^{l}
=
\mathbf{w}_{i}^{l}
\circ
\mathbf{a}(N_t,\theta_{j_{t}}).
\label{eq25}
\end{equation}
The same rotation rule is applied to the receive codewords. The corresponding
rotation parameters are given by
$\theta_{j_x}
=
-1+\frac{2(j_x-i)}{I_{l_x}}$, $j_x=1,\ldots,I_{l_x}$, $j_x\neq i$, and $x\in\{t,r\}$.

The proposed codebook employs this rotation-agnostic construction without
re-solving the optimization problem for each rotated codeword. For
comparison, we additionally consider a rotation-aware formulation that
explicitly enforces the SI constraint over all possible Tx/Rx rotation pairs.
Define \(\mathbf{D}_{x,j_x}=\operatorname{diag}
(\mathbf{a}(N_x,\theta_{j_x}))\).
Hence, the transmit and receive rotated codewords can equivalently be
written as
\begin{equation}
\mathbf{w}_{j_t}^{l}
=
\mathbf{D}_{t,j_t}\mathbf{w}_{i}^{l},
\qquad
\mathbf{f}_{j_r}^{l}
=
\mathbf{D}_{r,j_r}\mathbf{f}_{i}^{l}.
\label{eq27}
\end{equation}
Accordingly, the expected residual SI constraint is imposed on all
transmit--receive rotation pairs as
\begin{align}
\mathbb{E}_{\Delta}\!\left[
\left|
(\mathbf{f}_{j_r}^{l})^{H}
\hat{\mathbf{G}}_{\mathrm{Int}}
\mathbf{w}_{j_t}^{l}
\right|^{2}
\right]
&\leq \Gamma_{\mathrm{th}},\quad
\forall\, j_x
\label{eq28}
\end{align}
By replacing Constraint \eqref{eq:constraint3} with \eqref{eq28}, a rotation-aware
SI-constrained design is obtained. Similar to the primary-codeword
design, this formulation can be solved using the AO-SDR framework. Using Theorem~1 and \eqref{eq27}, \eqref{eq28} is equivalently reduced to
\begin{align}
\left|
(\mathbf{f}_{i}^{l})^{H}
\mathbf{D}_{r,j_r}^{H}
\mathbf{G}_{\mathrm{Int}}^{\mathrm{NF}}
\mathbf{D}_{t,j_t}
\mathbf{w}_{i}^{l}
\right|^{2}
&\leq
\Gamma'_{\mathrm{th}},
\quad \forall\,j_x.
\label{eq29}
\end{align}
Define the effective rotated SI channel as
\(\mathbf{G}_{\mathrm{Int}}^{\mathrm{NF}}(j_r,j_t)=
\mathbf{D}_{r,j_r}^{H}\mathbf{G}_{\mathrm{Int}}^{\mathrm{NF}}
\mathbf{D}_{t,j_t}\), and let
\(\tilde{\mathbf{G}}_{\mathrm{Int}}^{\mathrm{NF}}(j_r,j_t)\) denote its
zero augmentation to size \((N_r+1)\times(N_t+1)\).
Using the lifted matrices $\tilde{\mathbf{W}}$ and $\tilde{\mathbf{F}}$ defined
previously, the rotation-resilient SI constraint becomes
\begin{align}
\operatorname{Tr}\!\Big(
\tilde{\mathbf{F}}
\tilde{\mathbf{G}}_{\mathrm{Int}}^{\mathrm{NF}}(j_r,j_t)
\tilde{\mathbf{W}}
\big(
\tilde{\mathbf{G}}_{\mathrm{Int}}^{\mathrm{NF}}(j_r,j_t)
\big)^{H}
\Big)
&\leq
\Gamma'_{\mathrm{th}},\qquad \forall\,j_t,j_r.
\label{eq:rotation_trace}
\end{align}

For the alternating updates, the corresponding matrices
are
\begin{align}
\mathbf{Q}_{\tilde{\mathbf{F}}}(j_r,j_t)
&=
\big(
\tilde{\mathbf{G}}_{\mathrm{Int}}^{\mathrm{NF}}(j_r,j_t)
\big)^{H}
\tilde{\mathbf{F}}
\tilde{\mathbf{G}}_{\mathrm{Int}}^{\mathrm{NF}}(j_r,j_t),
\label{eq33a}\\
\mathbf{Q}_{\tilde{\mathbf{W}}}(j_r,j_t)
&=
\tilde{\mathbf{G}}_{\mathrm{Int}}^{\mathrm{NF}}(j_r,j_t)
\tilde{\mathbf{W}}
\big(
\tilde{\mathbf{G}}_{\mathrm{Int}}^{\mathrm{NF}}(j_r,j_t)
\big)^{H},
\label{eq33b}
\end{align}
Hence, the transmit and receive AO constraints are, respectively,
\begin{align}
\operatorname{Tr}\!\left(
\mathbf{Q}_{\tilde{\mathbf{F}}}(j_r,j_t)\tilde{\mathbf{W}}
\right)
&\leq \Gamma'_{\mathrm{th}},\qquad \forall\,j_x.
\label{eq34a}\\
\operatorname{Tr}\!\left(
\mathbf{Q}_{\tilde{\mathbf{W}}}(j_r,j_t)\tilde{\mathbf{F}}
\right)
&\leq \Gamma'_{\mathrm{th}},
\qquad \forall\,j_x.
\label{eq34b}
\end{align}
The PSD and constant-modulus diagonal constraints of the original
AO-SDR formulation are retained, while the rank-one constraints are
relaxed during each update process. Following randomized recovery and phase-only projection, Fig.~\ref{fig6}
shows that 95.8\% of the \(I_{l_t}I_{l_r}\) finest-layer rotation pairs
satisfy the prescribed SI threshold.

\subsubsection{Beam Broadening}
Following the hierarchical-codebook constructions in
\cite{noh2017multi,xiao2016hierarchical}, we employ an efficient beam
broadening method that maintains the
phase only constant-modulus structure of the resulting codewords. To avoid the accumulation of pattern distortion across the hierarchy,
each upper layer beam is directly synthesized from the finest-layer beams whose coverage intervals constitute the desired parent coverage. For the
binary hierarchy considered here, the \(i\)-th beam in layer \(l\), where
\(l\in\{1,\ldots,L-1\}\), is constructed from \(2^{L-l}\) finest-layer
beams.

To establish an initial guess for the beam-broadening optimization, the complex combining coefficient vector $\mathbf{c}^{(i,l)} = [c_{1}^{(i,l)},\ldots,c_{2^{L-l}}^{(i,l)}]^{T} \in \mathbb{C}^{2^{L-l}}$ is computed via a least-squares (LS) fit. Specifically, by sampling $Q$ angular directions $\theta_q \in \mathcal{C}(\mathbf{w}_{i}^{l})$ across both the interior and boundary regions of the spatial range, the aggregated sampled response matrix $\boldsymbol{g}_{t}^{i,l} \in \mathbb{C}^{Q \times 2^{L-l}}$ is constructed as
\begin{equation}
\boldsymbol{g}_{t}^{i,l}
=
\left[
\boldsymbol{g}_{t}
\left(\mathbf{w}_{(i-1)2^{L-l}+1}^{L}\right),
\ldots,
\boldsymbol{g}_{t}
\left(\mathbf{w}_{i2^{L-l}}^{L}\right)
\right].
\label{eq:broadening_sample_matrix}
\end{equation}
Targeting a uniform in-phase mainlobe response vector $\mathbf{b} = \mathbf{1}_{Q}$, the coefficient vector is determined by solving
\begin{equation}
\mathbf{c}^{(i,l)} = \arg\min_{\mathbf{c}} \left\| \boldsymbol{g}_{t}^{i,l}\mathbf{c} - \mathbf{b} \right\|_{2}^{2},
\label{eq:broadening_ls}
\end{equation}
which yields the closed-form solution
\begin{equation}
\mathbf{c}^{(i,l)} = \left[ (\boldsymbol{g}_{t}^{i,l})^{H} \boldsymbol{g}_{t}^{i,l} \right]^{-1} (\boldsymbol{g}_{t}^{i,l})^{H} \mathbf{b},
\label{eq38}
\end{equation}
assuming that
$(\boldsymbol{g}_{t}^{i,l})^{H}\boldsymbol{g}_{t}^{i,l}$ is non singular.
Consequently, the initial broadened codeword \(\mathbf{w}_{i}^{l,(0)}\) is synthesized as
\begin{equation}
{\mathbf{w}_{i}^{l,(0)}} = \sum_{u=1}^{2^{L-l}} c_{u}^{(i,l)} \mathbf{w}_{(i-1)2^{L-l}+u}^{L}.
\label{eq39}
\end{equation}

Since the LS-based combination in \eqref{eq39} does not generally satisfy the constant-modulus constraint, it is first mapped to a phase-only
feasible codeword, denoted by \(\mathbf{w}_{i}^{l,(1)}\). Motivated by phase-only beampattern synthesis methods that control the
mainlobe ripple and sidelobe level \cite{ran2024phase}, the antenna
phases are refined to reduce the in-band ripple and out-of-band
sidelobes while preserving the constant-modulus structure and accounting
for the SI constraint. Starting from $\mathbf{w}_{i}^{l,(1)}$, the
$p$-th refinement pass, for $p>1$, is given by
\begin{equation}
\mathbf{w}_{i}^{l,(p)}
=
\mathbf{w}_{i}^{l,(p-1)}
\odot
\exp\left(
j\boldsymbol{\delta}_{t,i,p}^{l}
\right),
\label{eq40}
\end{equation}
where $\boldsymbol{\delta}_{t,i,p}^{l}$ denotes the phase-correction
vector at the $p$-th refinement pass. The Rx codeword is refined
analogously using the corresponding phase-correction vector
$\boldsymbol{\delta}_{r,i,p}^{l}$. For this refinement, sampled
in-band and out-of-band spatial-frequency sets are used to evaluate the
mainlobe ripple and sidelobe level, respectively. The Tx and Rx antenna
phases are updated alternately using a constrained phase-only
optimization that minimizes
\begin{equation}
\mathcal{J}(\mathbf{x})
=
\mu_r e_r+\mu_s e_s+\mu_g e_g+\mu_\phi e_\phi
+\rho_r s_r^2+\rho_s s_s^2 ,
\label{eq:refinement_obj}
\end{equation}
where $e_r$ and $e_s$ are the normalized in-band ripple and
out-of-band sidelobe errors, respectively, $e_g$ penalizes deviation
from the desired beam gain, and $e_\phi$ regularizes the phase
deviation from the initial broadened codeword. The nonnegative
variables $s_r$ and $s_s$ relax the ripple and sidelobe constraints,
respectively. Hence, the corresponding specifications in
Table~\ref{tab:refinement} are design targets rather than strict
bounds. Both are controlled through their sampled constraints and
associated slack penalties, while $e_r$ and $e_s$ further penalize the
corresponding average errors. The Tx and Rx phase-refinement
subproblems are solved alternately using an SQP method, and the
refinement terminates when the relative change in the combined Tx/Rx
refinement score falls below $10^{-4}$. The resulting Tx/Rx pair is
then evaluated against the prescribed SI threshold, and the final
refined Tx codeword is denoted by $\mathbf{w}_{i}^{l}$.
\begin{table}[t]
\centering
\caption{Beam-broadening refinement parameters.}
\label{tab:refinement}
\begin{tabular}{l c}
\hline
Parameter & Value \\
\hline
Ripple weight, $\mu_r$ & $25$ \\
Sidelobe weight, $\mu_s$ & $2$ \\
Gain weight, $\mu_g$ & $0.8$ \\
Phase regularization, $\mu_\phi$ & $10^{-4}$ \\
Slack penalties, $\rho_r,\rho_s$ & $10^5,\,10^5$ \\
Layer~1 Tx/Rx ripple targets & $10\%/12\%$ \\
Layer~2 Tx/Rx ripple targets & $8\%/10\%$ \\
Layer~1 Tx/Rx sidelobe targets & $-10/-10$ dB \\
Layer~2 Tx/Rx sidelobe targets & $-10/-10$ dB \\
\hline
\end{tabular}
\end{table}
\subsection{Beam Training and Computational Complexity}

A key aim of the codebook design is to achieve the desired spatial
resolution with low training overhead. To accomplish this, we formulate
the training overhead as a minimization problem based on the number of
beams in the first layer. For the binary hierarchy considered in this
work ($m=2$), the number of codewords at the finest layer is
\(I_L=I_1 2^{L-1}\), where $I_1$ denotes the number of codewords in the
first layer. Each refinement halves the sector width and requires two
probes. Thus, the spatial width of each last-layer codeword should satisfy \(2/(I_1 2^{L-1})\leq\Delta\theta\), so the minimum number
of refinement stages is
\(L-1=\left\lceil\log_2(2/(I_1\Delta\theta))\right\rceil\).
For a single-side hierarchical search, the continuous training-overhead
approximation is
\(\mathcal{O}(I_1,\Delta\theta)=I_1+2\log_2(2/(I_1\Delta\theta))\).
The corresponding integer overhead is
\(\mathcal{O}_{\mathrm{int}}=I_1+2\left\lceil
\log_2(2/(I_1\Delta\theta))\right\rceil\), which lies between
\(\mathcal{O}(I_1,\Delta\theta)\) and
\(\mathcal{O}(I_1,\Delta\theta)+2\). For the continuous approximation,
\(\partial\mathcal{O}/\partial I_1=1-2/(I_1\ln2)\); its stationary
point is \(2/\ln2\approx2.885\), which gives
\(I_1^{\mathrm{opt}}=3\) after integer projection. To evaluate the training overhead of the proposed HCB, we compare it
with the hierarchical approaches in [27], [28]. As shown in Fig.~\ref{fig2} , the proposed HCB
achieves the minimum overhead for 52.9\% of the considered
spatial-resolution points, while the method in [28] achieves the
minimum for 47.1\%.

For joint Tx/Rx beam training, beam pairs are evaluated hierarchically
across the Tx and Rx codebooks.
 With $I_1=3$ on both sides, the first layer requires
$3\times3=9$ beam-pair measurements. Each subsequent common refinement
stage requires four measurements, while two additional measurements are
required per stage after either side reaches its final layer. Hence, the
total online beam-training overhead is
\begin{equation}
\begin{aligned}
\mathcal{O}_{\mathrm{align}}=9+4(\min(L_t,L_r)-1)+2|L_t-L_r|
\end{aligned}
\label{eq:complexityalign}
\end{equation}

where $L_t$ and $L_r$ denote the numbers of Tx and Rx hierarchical
layers, respectively. In contrast, exhaustive beam sweeping requires
$I_{L_t}I_{L_r}$ beam-pair measurements. For $L_t=L_r=3$, the proposed
search requires $17$ measurements instead of $144$, corresponding to an
$88.2\%$ reduction. For $L_t=4$ and $L_r=3$, the corresponding values
are $19$ and $288$, yielding a $93.4\%$ reduction.

The offline computational complexity is dominated by the AO-based
design of the primary Tx/Rx codeword pair. Each inner iteration solves
one Rx-side SDP and one Tx-side SDP, followed by
$N_{\mathrm{rand}}$ Gaussian-randomization trials. Accordingly,
\begin{equation}
\begin{aligned}
\mathcal{C}_{\mathrm{off}}
=
\mathcal{O}\Bigg(
\sum_{k=1}^{K_{\mathrm{out}}}J_{\mathrm{in}}^{(k)}
\Big[
&\mathcal{C}_{\mathrm{SDP}}(N_r+1)
+\mathcal{C}_{\mathrm{SDP}}(N_t+1) \\
&+N_{\mathrm{rand}}
\big(Q(N_t+N_r)+N_tN_r\big)
\Big]
\Bigg),
\end{aligned}
\label{eq:complexity}
\end{equation}
where $K_{\mathrm{out}}$ and $J_{\mathrm{in}}^{(k)}$ denote the numbers of outer and inner AO iterations, respectively,
$N_{\mathrm{rand}}$ is the number of Gaussian-randomization trials, and $\mathcal{C}_{\mathrm{SDP}}(n)$ denotes the solver-dependent
computational cost of an SDP with an $n\times n$ positive semidefinite
matrix variable. The measured offline runtimes are $185.22$~s,
$235.61$~s, and $396.22$~s for $(N_t,N_r)=(32,16)$, $(64,32)$, and
$(128,64)$, respectively.

\newcommand{\algstage}[1]{\Statex\hspace{-\algorithmicindent}\textbf{#1}}
\begin{algorithm}[t]
\footnotesize
\caption{Joint Tx/Rx SI-aware HCB design in mmWave ISAC systems}
\label{alg:joint_tx_rx_optimization}
\begin{algorithmic}[1]
\Require 
\Statex \(\mathbf{G}_{\mathrm{Int}}^{\mathrm{NF}}\), \(\Gamma_{\mathrm{th}}\), \(\epsilon^2\), \(L\), \(\mathcal{C}(\mathbf{v}_t^i)\), \(\mathcal{C}(\mathbf{v}_r^i)\), \(K\), \(J\), \(\beta\), \(m\), \(Q\)
\Ensure
\Statex Tx and Rx codebooks:
\(\mathcal{W}=\{\mathcal{W}^{l}\}_{l=1}^{L}, \
\mathcal{F}=\{\mathcal{F}^{l}\}_{l=1}^{L}\)
\vspace{0.5em}
\algstage{Step1: Primary codeword design}
\State Select the sector index \(i\) and set \(l=L\)
\State Initialize \(\text{k}= 0\) and $\mathbf{w}^L_{i}$ and $\mathbf{f}^L_{i}$
\While{$k \leq K$}
    \State \parbox[t]{\dimexpr\linewidth-\algorithmicindent\relax}{%
        \raggedright Update phase vectors $\mathbf{\Theta}_{t}^{i,(k)} = \angle (\boldsymbol{g}_{t}(\mathbf{w}_{i}^{L,(k-1)}))$ and $\mathbf{\Theta}_{r}^{i,(k)} = \angle (\boldsymbol{g}_{r}(\mathbf{f}_{i}^{L,(k-1)}))$\par
  \vspace{0.4\baselineskip}%
  }
    \State \parbox[t]{\dimexpr\linewidth-\algorithmicindent\relax} {%
        \raggedright Construct complex phase-aligned ideal beams \(\mathbf{v}_{t}^{i,(k)}\) and \(\mathbf{v}_{r}^{i,(k)}\) using the magnitude targets \eqref{eq12} as
    \(\mathbf{v}_{t}^{i,(k)}=\mathbf v_t^i\odot e^{j\mathbf{\Theta}_{t}^{i,(k)}}\) and 
    \(\mathbf{v}_{r}^{i,(k)}=\mathbf v_r^i\odot e^{j\mathbf{\Theta}_{r}^{i,(k)}}\)\par
  \vspace{0.4\baselineskip}%
  }
    \State Set \(j=0\)
    \While{$j \leq J$}
        \State Alternately solve the relaxed SDPs from \eqref{problem:SDR}
       \State \parbox[t]{0.86\linewidth}{%
        \raggedright Generate candidate vectors via Gaussian randomization\par
  \vspace{0.4\baselineskip}%
}
        \State Dehomogenize and project the candidate vectors
        \State \parbox[t]{0.86\linewidth}{%
        \raggedright Select the SI-feasible candidates with minimum projected objective\par
  \vspace{0.4\baselineskip}%
  }
        \State Update \(\mathbf{w}_{i}^{l}\) and \(\mathbf{f}_{i}^{l}\)
        \State $j \gets j+1$
        \State Inner convergence criterion\footnotemark ; \textbf{break} if satisfied
    \EndWhile
    \State $k \gets k+1$
    \State Outer convergence criterion; \textbf{break} if satisfied
\EndWhile
\State \Return The projected primary codewords \(\{\overset{*}{\mathbf{w}}^L_{n}, \overset{*}{\mathbf{f}}^L_{n}\}\)
\vspace{0.5em}
\algstage{Step2: Codeword rotation}
\State Build $\mathcal{W}^{l}$ and $\mathcal{F}^{l}$ by codeword rotation via \eqref{eq25}
\vspace{0.5em}
\algstage{Step3: Codeword broadening}
\While{$l > 1$}
  \State $l \gets l - 1$
  \State Select the $2^{L-l}$ finest-layer Tx/Rx codewords
  \State Form $\mathbf{w}_{i}^{l,(0)}$ and $\mathbf{f}_{i}^{l,(0)}$
  \State \parbox[t]{0.84\linewidth}{%
        \raggedright Project onto the phase-only feasible set to obtain
  $\mathbf{w}_{i}^{l,(1)}$ and $\mathbf{f}_{i}^{l,(1)}$\par
  \vspace{0.4\baselineskip}%
  }
  \State \parbox[t]{0.84\linewidth}{%
        \raggedright Refine the Tx/Rx phases until the ripple and
  sidelobe targets are satisfied and set the resulting as
$\mathbf{w}_{i}^{l}$ and $\mathbf{f}_{i}^{l}$\par
  \vspace{0.4\baselineskip}%
  }
  \State Generate layer-$l$ codewords by \textbf{codeword rotation}
\EndWhile
\State \Return codebooks $\mathcal{W}$, $\mathcal{F}$
\end{algorithmic}
\end{algorithm}\footnotetext{
The inner and outer iterations are terminated when the relative change in the
post-projection objective value falls below \(\tau=10^{-5}\). For each relaxed SDP solution, \(N_{\mathrm{rand}}\)
candidate vectors are generated using Gaussian randomization.
}
\section{Simulation Results}
We evaluate post-projection phase-only codewords using the parameters in
Table~\ref{tab:sim-params}, chosen to keep Problem \eqref{problem:optimization} feasible and limit
SI before LNA/ADC saturation \cite{sakhnini2023codebook}. Finite-resolution
hardware can implement these continuous phases by nearest-neighbor
quantization \cite{roberts2023lonestar}
\subsection{Simulation Setup}
\begin{table}[t]
\centering
\caption{Simulation Settings}
\label{tab:sim-params}
\setlength{\tabcolsep}{2pt}
\scriptsize
\begin{tabularx}{\columnwidth}{@{}p{0.40\columnwidth}X@{}}
\hline
\textbf{Parameter}                 & \textbf{Value} \\
\hline
System                             & Monostatic mmWave ISAC \\
Beamforming architecture                   & Analog, phase-only \\
Array geometry & ULA (TX/RX)\\
TX / RX / UE antennas                   & $N_t=32$, $N_r=16$, $N_\text{UE}=1$ \\
Carrier frequency                  & 24 GHz \\
Thermal noise power (RX)           & $-80$ dBm \\
TX power & $30$ dBm\\
UE-TX distance (link budget)   & 100 m \\
Target distance/RCS & $40$ m / $1~\mathrm{m}^2$\\
TX/RX array beamforming gain     & 15 dBi / 12 dBi \\
False-alarm probability            & $\text{P}_{\text{FA}}\in\{10^{-2},\ 10^{-4}\}$ \\
Tx/Rx array separation & $0.12$ m\\
Tx/Rx relative orientation & Parallel and center-aligned\\
Near-field SI attenuation & $\sqrt{\eta_{q,p}}=1/d_{q,p}$\\
SI power gain, $10\log_{10}|\mathrm{g}_{\mathrm{Int}}|^2$ & $[-20,\,50]$ dB \\
Target azimuth set                  & $50^\circ$ to $90^\circ$ (step $10^\circ$) \\
UE azimuth/elevation angles & $40^\circ$--$90^\circ$ (step $10^\circ$) / $0^\circ$\\
Channel model
& One LoS + three NLoS UE paths; single LoS target \\
SI channel model & Spherical-wave model\\
Angular-grid size & \(Q=512\) \\
Codebook structure &  SI-aware HCB, 3 and 4 layers \\
Gaussian randomizations & \(2000\) \\
Beam search policy              & hierarchical search \\
Detector & Single-pulse noncoherent energy test\\
$P_{\mathrm{D}}$ computation &Analytic (Marcum-$Q$) \\
\hline
\end{tabularx}
\end{table}
The normalized spherical-wave coupling matrix satisfies
\(\|\mathbf G_{\mathrm{Int}}^{\mathrm{NF}}\|_F=1\); unless stated
otherwise, \(g_{\mathrm{Int}}=0\) dB,
\(\epsilon^2=-\infty\) dB, \(\beta=0.5\), and
\(\mathcal C(\mathbf v_x^i)=2/12\). The projected objective stabilizes
within the limits \(K=40\) and \(J=5\).
\subsection{HCB Properties}
\begin{figure}[tbp]
    \centering
\includegraphics[width=.95\columnwidth]{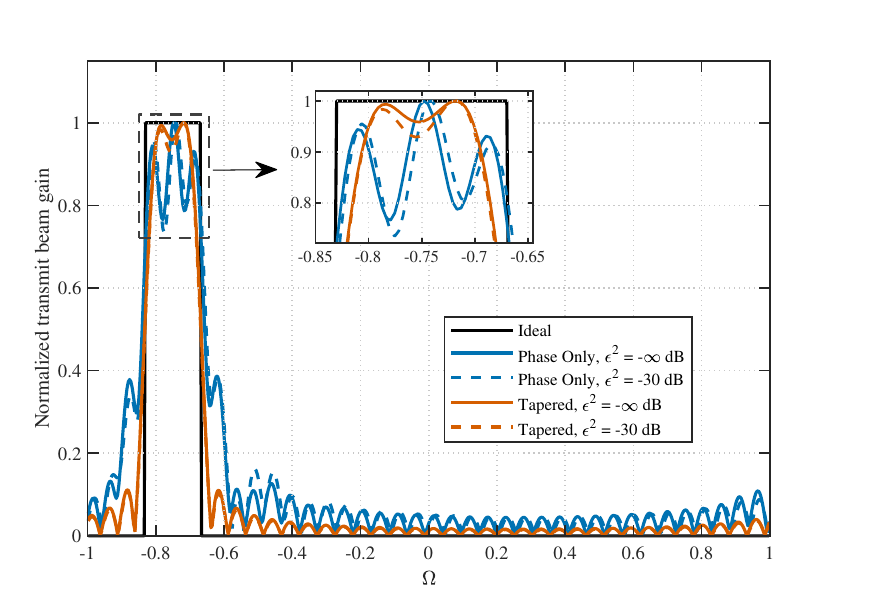}
    \caption{Phase-only and amplitude-tapered primary-codeword beampatterns versus the
ideal codeword under different SI-channel estimation-error variances.}
    \label{fig4}
\end{figure}

\begin{figure}[tbp]
\centering
\includegraphics[width=\columnwidth]{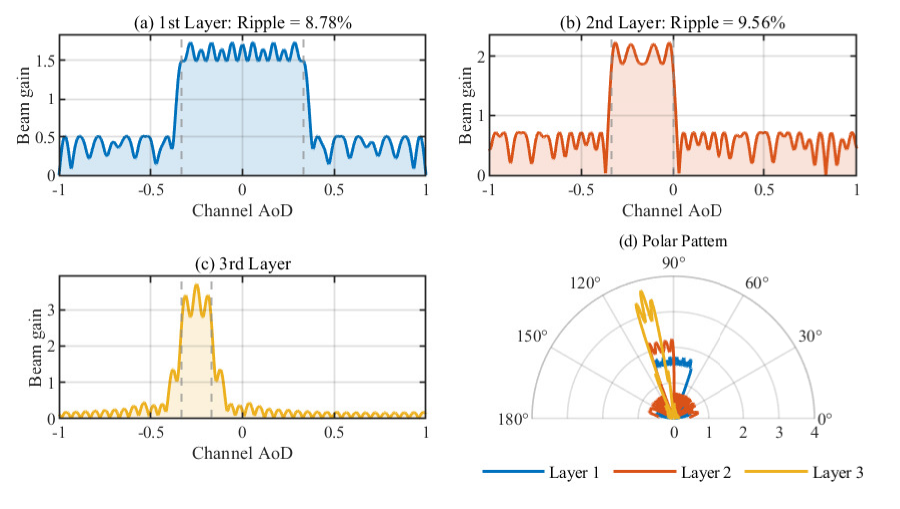}
\caption{Illustration of the three-layer hierarchical codebook and its
corresponding beam patterns.}
    \label{fig5}
\end{figure}

Fig.~\ref{fig4} shows the projected beam
\(\mathbf w_2^3\), covering
\([{-10}/{12},{-8}/{12}]\), for several uncertainty levels. The
amplitude-tapered benchmark instead imposes
\(|w_p|\leq1/\sqrt{N_t}\) and \(|f_q|\leq1/\sqrt{N_r}\), making each AO
update a QCQP. Increasing \(\epsilon^2\) degrades the ideal fit, but the
phase-only beam retains its sector shape in the tested cases; this is a
qualitative sensitivity illustration rather than a system-level
robustness study.
Fig.~\ref{fig5} shows representative Layer~3, Layer~2, and Layer~1 beams. The
latter two, $\mathbf{w}_3^2$ and $\mathbf{w}_2^1$, combine two and four
finest-layer beams, namely
$\{\mathbf{w}_5^3,\mathbf{w}_6^3\}$ and
$\{\mathbf{w}_5^3,\mathbf{w}_6^3,\mathbf{w}_7^3,\mathbf{w}_8^3\}$,
respectively. Narrower beams provide higher gain and finer refinement.
\subsection{SI-Aware Evaluation of HCBSIR}
\begin{figure}[tbp]
    \centering
\includegraphics[width=.9\columnwidth]{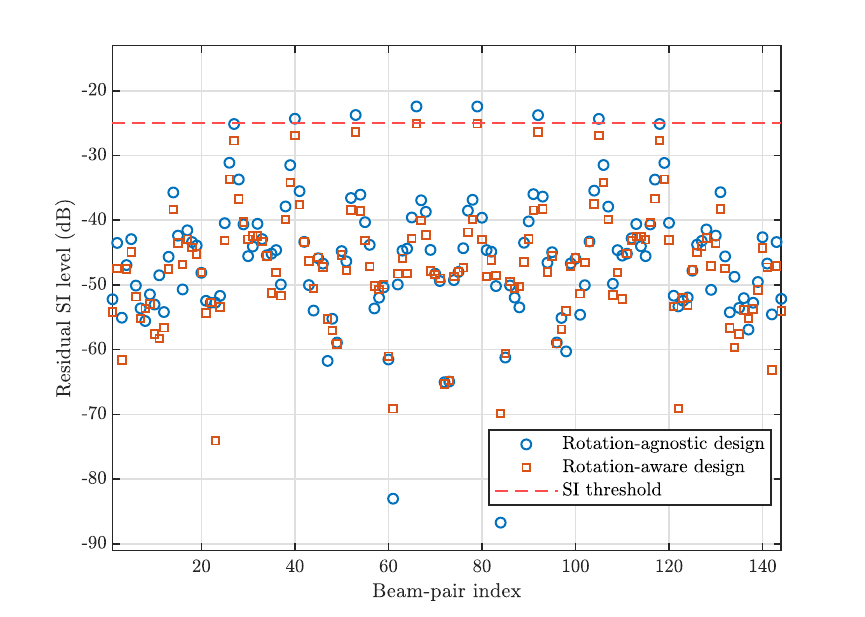}
    \caption{Effect of beam rotation on the proposed primary-codeword design.}
    \label{fig6}
\end{figure}

\begin{figure}[!t]
    \centering
    \subfloat[Sensing SINR versus SI power gain.\label{fig7_a}]{%
        \includegraphics[width=.92\columnwidth]{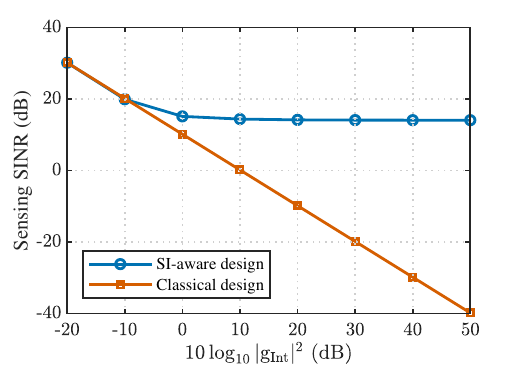}}\\[-0.15em]
    \subfloat[Average user rate versus SI power gain.\label{fig7_b}]{%
        \includegraphics[width=.92\columnwidth]{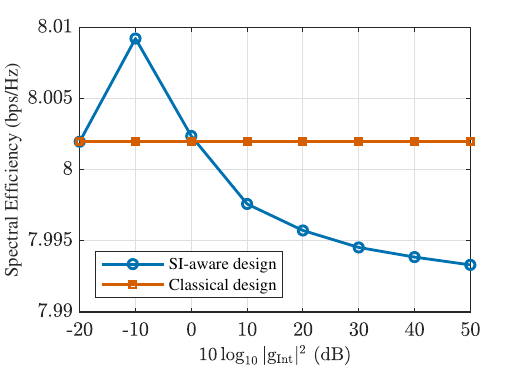}}
    \caption{Performance comparison of SI-aware and classical codeword
designs.}
    \label{fig7}
\end{figure}

Fig.~\ref{fig6} evaluates all \(12\times12=144\) rotated Tx/Rx pairs from the primary post-projection phase-only codeword  pairs.
The rotation-aware design \eqref{eq28} satisfies the SI threshold for
every pair, whereas direct rotation \eqref{eq25} is feasible for
\(95.8\%\) and violates it for \(4.2\%\). We therefore use the
lower-complexity rotation-agnostic construction for HCBSIR below, while
the rotation-aware variant remains preferable when strict all-pair compliance is required.
The evaluation uses one downlink UE and one LoS target. The UE channel
has one dominant LoS path and three NLoS rays at
\(-10^\circ,5^\circ,15^\circ\), with relative amplitudes
\(0.5,0.3,0.2\), random phases over \([0,2\pi]\), and 50 realizations per UE--target angle.
The post-beamforming communication SNR is
\(\gamma^c_{\mathrm{eff}}
=(P_c/\sigma_{z_c}^2)|\mathbf h^H\mathbf w|^2\),
where \(P_c\) denotes the communication transmit power, yielding spectral efficiency
\(\log_2(1+\gamma^c_{\mathrm{eff}})\). For sensing,
\(\gamma^r_{\mathrm{eff}}
=(P_r/(\sigma_{\mathbf z_s}^2\|\mathbf f\|^2))
|\mathbf f^H\mathbf G_{\mathrm{Tar}}\mathbf w|^2\),
where \(P_r\) denotes the sensing transmit power, and
\begin{equation}
\lambda=\frac{\gamma^r_{\mathrm{eff}}}{{1 + \mathrm{INR}_{\mathrm{SI}}}}
\label{eq37}
\end{equation}
where $\mathrm{INR}_{\mathrm{SI}}$ is the residual SI-to-noise ratio and given by
\begin{equation}
\mathrm{INR}_{\mathrm{SI}}
=
\frac{P_r |\mathbf{f}^H \hat{\mathbf{G}}_{\mathrm{Int}} \mathbf{w}|^2}{\sigma_{\mathbf z_s}^2 \|\mathbf f\|^2}.
\end{equation}
Accordingly, under the adopted uncertainty model in \eqref{eq10}, the expected residual
SI-to-noise ratio is
\begin{equation}
\mathbb{E}_{\boldsymbol{\Delta}}
\!\left[\mathrm{INR}_{\mathrm{SI}}\right]
=
\frac{P_r|\mathrm{g}_{\mathrm{Int}}|^2}
{\sigma_{\mathbf z_s}^2\|\mathbf f\|^2}
\left(
\left|
\mathbf f^H
\mathbf G_{\mathrm{Int}}^{NF}
\mathbf w
\right|^2
+
\epsilon^2
\|\mathbf f\|^2\|\mathbf w\|^2
\right).
\label{eq:expected_INR_SI}
\end{equation}
Fig.~\ref{fig7} compares the SI-aware design with a classical design
without constraint~\eqref{eq:constraint3}. For each value of
\(10\log_{10}|\mathrm{g}_{\mathrm{Int}}|^2\), the recovered codeword is checked
against \(\Gamma_{\mathrm{th}}\). The SI-aware sensing SINR remains nearly
constant above 0 dB, whereas the classical value collapses; the maximum
communication-rate loss is only \(0.11\%\).
\subsection{ISAC Results}
We compare three- and four-layer HCBSIR with the corresponding DFT
hierarchy (HCBDFT) \cite{noh2017multi} and three-layer HCBSIR with
SI-aware CISSIR. For each UE--target angle, Fig.~\ref{fig1}'s search
selects final-layer unit-norm $\mathbf w$ and $\mathbf f$. The shared transmit codeword $\mathbf w$ is selected based on a weighted
combination of normalized communication and target-illumination beam
powers. Specifically, the selection metric is
$|\mathbf h^H\mathbf w|^2+\eta|\mathbf a_t^H\mathbf w|^2$ for
communication results and
$|\mathbf a_t^H\mathbf w|^2+\eta|\mathbf h^H\mathbf w|^2$ for sensing
results, where weight $\eta$ is $0.25$. The receive codeword
$\mathbf f$ is selected by maximizing the normalized target receive
beam power $|\mathbf f^H\mathbf a_r|^2$.
\subsubsection{Communication Results}
\begin{figure}[!t]
    \centering
    \subfloat[LoS channel.\label{fig8_a}]{%
        \includegraphics[width=0.92\columnwidth]{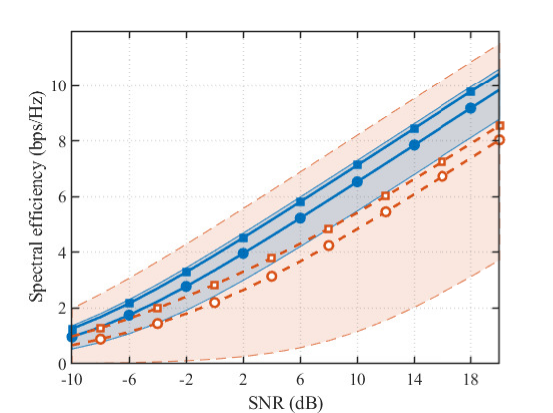}}\\[-0.2em]
    \subfloat[NLoS multipath channel.\label{fig8_b}]{%
        \includegraphics[width=0.95\columnwidth,trim=0 0.70cm 0 0,clip]{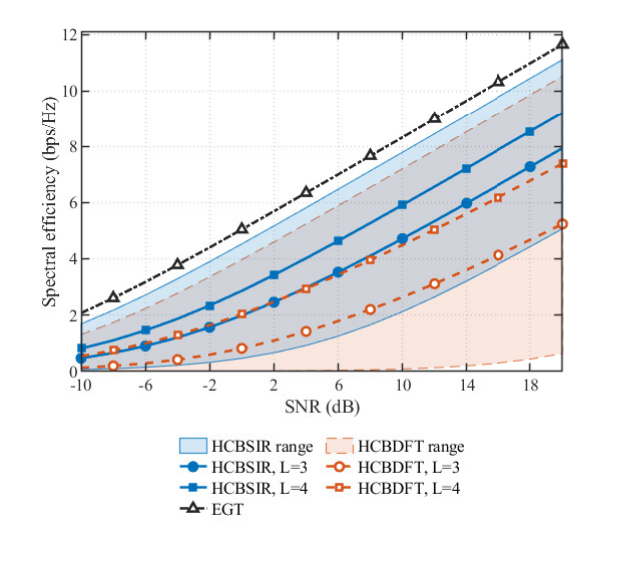}}
    \caption{Communication spectral efficiency of HCBSIR and HCBDFT.
Shaded regions indicate the 5th-95th percentile intervals.}
    \label{fig8}
\end{figure}

Fig.~\ref{fig8} reports mean spectral efficiency and 5th--95th percentiles over 30 joint
angles for LoS and \(30\times50=1500\) samples for NLoS. Each method
reuses one offline codebook and the same selection weights.
HCBSIR yields higher mean spectral efficiency and narrower percentile bands than HCBDFT,
with a larger advantage under multipath because its sector coverage is
less sensitive to DFT-grid mismatch. Equal Gain Transmission (EGT) is the constant-modulus
perfect-CSI, unquantized-phase upper bound.

\subsubsection{Sensing Results}
\begin{figure}[!tbp]
    \centering
    \includegraphics[width=.98\columnwidth]{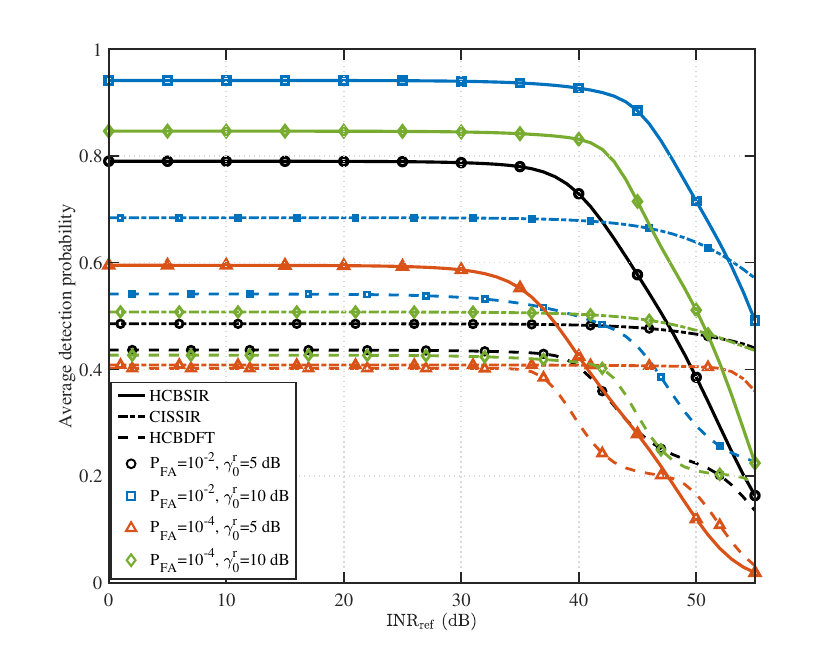}
    \caption{Average detection probability versus the $\mathrm{INR}_{\mathrm{ref}}$ for HCBSIR, HCBDFT, and the CISSIR benchmark. HCBSIR and HCBDFT use the hierarchical
$3/6/12$ codebooks, whereas CISSIR operates on a flat $12$-beam
codebook. The actual post-beamforming residual SI is evaluated
separately for the beam pair selected by each method.}
    \label{fig9}
\end{figure}

Fig.~\ref{fig9} reports average detection probability versus
\(\mathrm{INR}_{\mathrm{ref}}=P_r|g_{\mathrm{Int}}|^2/
\sigma_{\mathbf z_s}^2\), which is independent of beam selection.
Equation~\eqref{eq:expected_INR_SI} gives each selected pair's residual
SI. We use pre-beamforming target SNRs
\(\gamma_0^r=P_r|\eta_{\mathrm{Tar}}|^2/\sigma_{\mathbf z_s}^2\) of 5
and 10 dB and average over all realizations. HCBSIR remains fully
SI-feasible up to \(10\log_{10}|\mathrm{g}_{\mathrm{Int}}|^2=11.59\) dB; the fixed codebook is
also shown beyond that point. Phased-array CISSIR uses the same normalized
SI channel and target, \(\varepsilon=\sqrt{\Gamma'}\), and its
asymmetric-array feasibility split.

For detection, residual SI at the selected pair's output is approximated
as circular-Gaussian effective noise with variance
$\sigma_{\mathrm{eff}}^2=\sigma_{\mathbf z_s}^2
\left(1+\mathbb{E}_{\boldsymbol{\Delta}}
[\mathrm{INR}_{\mathrm{SI}}]\right)\), while the conditional target
return is deterministic. The normalized energy test is
\begin{equation}
\frac{|y_s|^2}{\sigma_{\mathrm{eff}}^2}
\underset{\mathcal{H}_0}{\overset{\mathcal{H}_1}{\gtrless}}
\delta .
\label{eq:detection_test}
\end{equation}
where \(\mathcal H_0,\mathcal H_1\) denote target absence/presence
\cite{dong2022sensing}. Under \(\mathcal H_1\),
\begin{equation}
P_D = \Pr\left\{ \frac{|y_s|^2}{\sigma_{\mathrm{eff}}^2} > \delta \mid \mathcal{H}_1 \right\} = Q_1\left(\sqrt{2\lambda}, \sqrt{2\delta}\right),
\label{eq:detection_probability}
\end{equation}
where \(Q_1\) is the first-order Marcum \(Q\)-function and
\(\delta=-\ln P_{\mathrm{FA}}\). Thus Fig.~\ref{fig9} is an idealized
single-pulse result. 
HCBSIR provides more consistent performance across UE--target angular
variations and exceeds HCBDFT over most tested SI levels because its sector beams reduce angular mismatch. Relative to CISSIR,
HCBSIR trades some SI suppression for wider coverage and hierarchical
search; local curve crossings reflect the joint dependence on target
gain and residual SI.

These results demonstrate the coverage--SI--overhead trade-off under the
considered simplified single-pulse model, not cluttered or multi-target
detection performance.
\section{Conclusion}
HCBSIR designs one robust phase-only primary Tx/Rx pair and constructs a
hierarchy by rotation and broadening. The rotation-agnostic version
achieves 95.8\% all-pair SI feasibility at lower offline cost, while the
rotation-aware version enforces every pair. In the considered
single-UE/single-LoS-target setting, HCBSIR improves communication
consistency and detection probability over HCBDFT and offers wider
coverage and lower training overhead than flat CISSIR, at the cost of
weaker SI suppression.

Future work should examine multi-user and multi-target scenes with clutter,
measured or calibration-driven SI models, and finite-resolution phase
shifters. Extending the design to planar and hybrid arrays, while explicitly
controlling sidelobes and mainlobe ripple, would also strengthen its
deployment relevance.

\appendices
\section{Proof of Theorem~\ref{thm:si-equivalence}}\label{app:si-proof}
Let \(a=\mathbf f^H\mathbf G_{\mathrm{Int}}^{\mathrm{NF}}\mathbf w\)
and \(b=\mathbf f^H\boldsymbol{\Delta}\mathbf w\). From \eqref{eq10},
the expected SI is \(|g_{\mathrm{Int}}|^2\mathbb E_\Delta|a+b|^2\).
Because \(\mathbb E_\Delta[b]=0\), the cross terms vanish; the i.i.d.
uncertainty entries give
\(\mathbb E_\Delta|b|^2=\epsilon^2\|\mathbf f\|_2^2\|\mathbf w\|_2^2\).
Substitution in \eqref{eq:constraint3}, followed by rearrangement and the unit-norm
phase-only constraints, gives the stated result.

% Balance the final bibliography page between the two columns.
\IEEEtriggeratref{20}
\bibliography{Refrence}

@IEEEtranBSTCTL{IEEEexample:BSTcontrol,
CTLuse_forced_etal       = "yes",
 CTLdash_repeated_names = "no",
CTLmax_names_forced_etal = "1",
CTLnames_show_etal       = "1" }

@article{chai2026discrete,
  title={Discrete codebook design for self-interference suppression in mmWave ISAC},
  author={Chai, Guang and Yu, Zhibin and Wagner, Thomas and Wu, Xiaofeng and Caire, Giuseppe},
  journal={IEEE Transactions on Wireless Communications},
  year={2026},
  publisher={IEEE}
}

@inproceedings{wang2020self,
  title={Self-interference cancellation based hybrid beamforming design for full-duplex mm{W}ave communication with partially-connected structures},
  author={Wang, Gengshan and Yang, Zhijia and Gong, Tierui and Xie, Chuang},
  booktitle={2020 IEEE 20th International Conference on Communication Technology (ICCT)},
  pages={366--371},
  year={2020},
  organization={IEEE}
}

@article{roberts2023lonestar,
  title={LONESTAR: Analog beamforming codebooks for full-duplex millimeter wave systems},
  author={Roberts, Ian P and Vishwanath, Sriram and Andrews, Jeffrey G},
  journal={IEEE Transactions on Wireless Communications},
  volume={22},
  number={9},
  pages={5754--5769},
  year={2023},
  publisher={IEEE}
}

@inproceedings{chen2022pre,
  title={Pre-scaling and codebook design for joint radar and communication based on index modulation},
  author={Chen, Shengyang and Kaushik, Aryan and Masouros, Christos},
  booktitle={GLOBECOM 2022-2022 IEEE Global Communications Conference},
  pages={6037--6041},
  year={2022},
  organization={IEEE}
}

@inproceedings{pucci2024performance,
  title={Performance Analysis of Multistatic Integrated Sensing and Communication in the Near/Far Field},
  author={Pucci, Lorenzo and Dehkordi, Saeid K and Jung, Peter and Paolini, Enrico and Giorgetti, Andrea and Caire, Giuseppe},
  booktitle={2024 IEEE 35th International Symposium on Personal, Indoor and Mobile Radio Communications (PIMRC)},
  pages={1--7},
  year={2024},
  organization={IEEE}
}

@inproceedings{sakhnini2023codebook,
  title={A codebook approach to spillover cancellation in multi-antenna radar and communication systems},
  author={Sakhnini, Adham and Bourdoux, Andr{\'e} and Pollin, Sofie},
  booktitle={2023 IEEE 3rd International Symposium on Joint Communications \& Sensing (JC\&S)},
  pages={1--6},
  year={2023},
  organization={IEEE}
}

@article{xiao2016hierarchical,
  title={Hierarchical codebook design for beamforming training in millimeter-wave communication},
  author={Xiao, Zhenyu and He, Tong and Xia, Pengfei and Xia, Xiang-Gen},
  journal={IEEE Transactions on Wireless Communications},
  volume={15},
  number={5},
  pages={3380--3392},
  year={2016},
  publisher={IEEE}
}

@article{qi2020hierarchical,
  title={Hierarchical codebook-based multiuser beam training for millimeter wave massive {MIMO}},
  author={Qi, Chenhao and Chen, Kangjian and Dobre, Octavia A and Li, Geoffrey Ye},
  journal={IEEE Transactions on Wireless Communications},
  volume={19},
  number={12},
  pages={8142--8152},
  year={2020},
  publisher={IEEE}
}

@article{noh2017multi,
  title={Multi-resolution codebook and adaptive beamforming sequence design for millimeter wave beam alignment},
  author={Noh, Song and Zoltowski, Michael D and Love, David J},
  journal={IEEE Transactions on Wireless Communications},
  volume={16},
  number={9},
  pages={5689--5701},
  year={2017},
  publisher={IEEE}
}

@article{dong2022sensing,
  title={Sensing as a service in {6G} perceptive networks: A unified framework for {ISAC} resource allocation},
  author={Dong, Fuwang and Liu, Fan and Cui, Yuanhao and Wang, Wei and Han, Kaifeng and Wang, Zhiqin},
  journal={IEEE Transactions on Wireless Communications},
  volume={22},
  number={5},
  pages={3522--3536},
  year={2022},
  publisher={IEEE}
}

@article{hao2024joint,
  title={Joint beamforming design for hybrid {RIS}-assisted mm{W}ave {ISAC} system relying on hybrid precoding structure},
  author={Hao, Wanming and Qu, Yongchao and Zhou, Shuang and Wang, Fang and Lu, Zhaoming and Yang, Shouyi},
  journal={IEEE Internet of Things Journal},
  volume={11},
  number={18},
  pages={29455--29469},
  year={2024},
  publisher={IEEE}
}

@article{xue2024survey,
  title={A survey of beam management for mm{W}ave and THz communications towards {6G}},
  author={Xue, Qing and Ji, Chengwang and Ma, Shaodan and Guo, Jiajia and Xu, Yongjun and Chen, Qianbin and Zhang, Wei},
  journal={IEEE Communications Surveys \& Tutorials},
  volume={26},
  number={3},
  pages={1520--1559},
  year={2024},
  publisher={IEEE}
}

@article{zhang2017codebook,
  title={Codebook design for beam alignment in millimeter wave communication systems},
  author={Zhang, Jianjun and Huang, Yongming and Shi, Qingjiang and Wang, Jiaheng and Yang, Luxi},
  journal={IEEE Transactions on Communications},
  volume={65},
  number={11},
  pages={4980--4995},
  year={2017},
  publisher={IEEE}
}

@article{alkhateeb2014channel,
  title={Channel estimation and hybrid precoding for millimeter wave cellular systems},
  author={Alkhateeb, Ahmed and El Ayach, Omar and Leus, Geert and Heath, Robert W},
  journal={IEEE journal of selected topics in signal processing},
  volume={8},
  number={5},
  pages={831--846},
  year={2014},
  publisher={IEEE}
}

@article{hernangomez2025cissir,
  title={{CISSIR}: Beam codebooks with self-interference reduction guarantees for integrated sensing and communication beyond {5G}},
  author={Hernang{\'o}mez, Rodrigo and Fink, Jochen and Cavalcante, Renato Lu{\'\i}s Garrido and Sta{\'n}czak, S{\l}awomir},
  journal={IEEE Transactions on Wireless Communications},
  volume={25},
  pages={6523--6537},
  year={2026},
  doi={10.1109/TWC.2025.3625372},
  publisher={IEEE}
}

@article{yu2020improved,
  title={An improved beam training scheme under hierarchical codebook},
  author={Yu, Hongkang and Guan, Pengxin and Qu, Wanyue and Zhao, Yuping},
  journal={IEEE Access},
  volume={8},
  pages={53627--53635},
  year={2020},
  publisher={IEEE}
}

@article{liu2023joint,
  title={Joint transmit and receive beamforming design in full-duplex integrated sensing and communications},
  author={Liu, Ziang and Aditya, Sundar and Li, Hongyu and Clerckx, Bruno},
  journal={IEEE Journal on Selected Areas in Communications},
  volume={41},
  number={9},
  pages={2907--2919},
  year={2023},
  publisher={IEEE}
}

@article{grant2020cvx,
  title={CVX: Matlab software for disciplined convex programming, version 2.2},
  author={Grant, Michael},
  journal={http://cvxr. com/cvx},
  year={2020}
}

@article{wu2019intelligent,
  title={Intelligent reflecting surface enhanced wireless network via joint active and passive beamforming},
  author={Wu, Qingqing and Zhang, Rui},
  journal={IEEE transactions on wireless communications},
  volume={18},
  number={11},
  pages={5394--5409},
  year={2019},
  publisher={IEEE}
}

@book{skolnik1980introduction,
  title={Introduction to radar systems},
  author={Skolnik, Merrill Ivan and others},
  volume={3},
  year={1980},
  publisher={McGraw-hill New York}
}

@inproceedings{maschietti2017robust,
  title={Robust location-aided beam alignment in millimeter wave massive {MIMO}},
  author={Maschietti, Flavio and Gesbert, David and de Kerret, Paul and Wymeersch, Henk},
  booktitle={GLOBECOM 2017-2017 IEEE global communications conference},
  pages={1--6},
  year={2017},
  organization={IEEE}
}

@article{song2019efficient,
  title={Efficient beam alignment for millimeter wave single-carrier systems with hybrid {MIMO} transceivers},
  author={Song, Xiaoshen and Haghighatshoar, Saeid and Caire, Giuseppe},
  journal={IEEE Transactions on Wireless Communications},
  volume={18},
  number={3},
  pages={1518--1533},
  year={2019},
  publisher={IEEE}
}

@article{najafabadi2022low,
  title={Low-cost multibeam millimeter-wave array antennas for {5G} mobile applications},
  author={Najafabadi, Amir Mohsen Ahmadi and Ghani, Firas Abdul and Tekin, Ibrahim},
  journal={IEEE Transactions on Vehicular Technology},
  volume={71},
  number={12},
  pages={12450--12460},
  year={2022},
  publisher={IEEE}
}

@article{zhuo2024multi,
  title={Multi-Beam Integrated Sensing and Communication: State-of-the-Art, Challenges and Opportunities},
  author={Zhuo, Yinxiao and Mao, Tianqi and Li, Haojin and Sun, Chen and Wang, Zhaocheng and Han, Zhu and Chen, Sheng},
  journal={IEEE Communications Magazine},
  volume={62},
  number={9},
  pages={90--96},
  year={2024},
  publisher={IEEE}
}

@article{hur2013millimeter,
  title={Millimeter wave beamforming for wireless backhaul and access in small cell networks},
  author={Hur, Sooyoung and Kim, Taejoon and Love, David J and Krogmeier, James V and Thomas, Timothy A and Ghosh, Amitava},
  journal={IEEE transactions on communications},
  volume={61},
  number={10},
  pages={4391--4403},
  year={2013},
  publisher={IEEE}
}

@article{qi2022hybrid,
  title={Hybrid beamforming for millimeter wave {MIMO} integrated sensing and communications},
  author={Qi, Chenhao and Ci, Wei and Zhang, Jinming and You, Xiaohu},
  journal={IEEE Communications Letters},
  volume={26},
  number={5},
  pages={1136--1140},
  year={2022},
  publisher={IEEE}
}

@article{roberts2021millimeter,
  title={Millimeter-wave full duplex radios: New challenges and techniques},
  author={Roberts, Ian P and Andrews, Jeffrey G and Jain, Hardik B and Vishwanath, Sriram},
  journal={IEEE Wireless Communications},
  volume={28},
  number={1},
  pages={36--43},
  year={2021},
  publisher={IEEE}
}

@article{jiang2005spherical,
  title={Spherical-wave model for short-range {MIMO}},
  author={Jiang, Jeng-Shiann and Ingram, Mary Ann},
  journal={IEEE Transactions on Communications},
  volume={53},
  number={9},
  pages={1534--1541},
  year={2005},
  publisher={IEEE}
}

@ARTICLE{11316595,
  author={Rezapour, Ali and Mohammad Razavizadeh, S.},
  journal={IEEE Access}, 
  title={{Joint Beamforming and Self-Interference Reduction in Multi-Beam mmWave Integrated Sensing and Communication (ISAC) Systems}}, 
  year={2026},
  volume={14},
  number={},
  pages={1088-1100},
  doi={10.1109/ACCESS.2025.3649119}}

@article{ran2024phase,
  title={Phase-only beampattern synthesis for maximizing mainlobe gain via Riemannian Newton method},
  author={Ran, Longyao and Feng, Qi and Chen, Shengyao and Xi, Feng and Liu, Zhong},
  journal={Signal Processing},
  volume={221},
  pages={109476},
  year={2024},
  publisher={Elsevier}
}

@article{hojjati2026optimal,
  title={Optimal Resource Allocation in Relay-Assisted ISAC Systems via Deep Reinforcement Learning},
  author={Hojjati, Hamidreza and Rezapour, Ali and Razavizadeh, S Mohammad},
  journal={IEEE Open Journal of the Communications Society},
  year={2026},
  publisher={IEEE}
}
\bibliographystyle{IEEEtran}

\vfill
\end{document}